\documentclass[aps,prl,twocolumn,showpacs,superscriptaddress,floatfix]{revtex4-1}
\usepackage{array}
\usepackage{graphicx,amsmath,amssymb}
\usepackage[usenames]{color}
\usepackage[dvipsnames]{xcolor}
\usepackage[colorlinks=true,linkcolor=blue,anchorcolor=blue,citecolor=blue,urlcolor=blue]{hyperref}
\begin{document}

\title{Maintaining time resource in criticality-enhanced quantum metrology by dissipation suppression with gain-loss balance
}

\author{Qiu-Yi Chen}
\affiliation{School of Physical Science and Technology, Lanzhou University, Lanzhou 730000, China}
\affiliation{Lanzhou Center for Theoretical Physics, Lanzhou University, Lanzhou 730000, China}

\author{Zu-Jian Ying}
\email{Corresponding author: yingzj@lzu.edu.cn}
\affiliation{School of Physical Science and Technology, Lanzhou University, Lanzhou 730000, China}
\affiliation{Lanzhou Center for Theoretical Physics, Lanzhou University, Lanzhou 730000, China}

\begin{abstract}
Time can be a measurement precision (MP) resource in criticality-enhanced quantum metrology in the sense that the MP persistently grows with time in an ideal situation. However, in reality this time resource is always suppressed by dissipation in long-time evolution. In this work we propose to maintain the increasing trend of the time resource by gain-loss balance in dissipative systems. Indeed, by solving Lindblad master equation for dynamics of a general quadratic model of bosonic mode, we numerically and analytically show that the MP and its upper bound--the quantum Fisher information--manifest a quadratic increasing law in the absence of dissipation but ruined by an exponential decay in the presence of dissipation. Nevertheless, with the gain-loss balance, the increasing trend is restored to a linear increasing law in long-time evolution, which maintains the persistent growing of time resource. The quadratic law can also be retrieved in larger gain.
We also provide the optimal scheme to realize saturated MP. Our proposal paves a way to save the time resource in combining with criticality resource for quantum metrology in realistic systems.
\end{abstract}
\pacs{ }
\maketitle


{\it Introduction.---}Recently significant efforts have been dedicated to the development of quantum
metrology (QM) which is a cornerstone of quantum
technologies~\cite{Garbe2020,Montenegro2021-Metrology,Chu2021-Metrology,Garbe2021-Metrology,Ilias2022-Metrology, Ying2022-Metrology,Gietka2023PRL-Squeezing,YangZheng2023SciChina,Hotter2024-Metrology,Alushi2024PRL,Mukhopadhyay2024PRL,Mihailescuy2024,
Ying-Topo-JC-nonHermitian-Fisher,*Ying-Topo-JC-nonHermitian-Fisher-Cover,Ying-g2hz-QFI-2024,*Ying-g2hz-QFI-2024-Cover,
Ying-g1g2hz-QFI-2025,Ying2025g2A4,*Ying2025g2A4-Cover,Ying-g2Stark-QFI-2025,Gietka2025PRL100802,Mihailescu2025CQMtutorial,QiaoFeng2026SpinSqueeze,QiuYi2025gA2,QiaoFeng2016AsymPolaron,
Degen2017-QuantSensing,Pezze2018entangelment,Maccone2020Squeezing,Lawrie2019Squeezing,Gietka2023PRL2-Squeezing,Gietka2023PRL-Squeezing,Candeloro2021-Squeezing}. In such a contemporary trend, exploring and maintaining potential quantum resources of high measurement precisions (MPs)~\cite{Degen2017-QuantSensing,Pezze2018entangelment,Maccone2020Squeezing,Lawrie2019Squeezing,Gietka2023PRL2-Squeezing,Gietka2023PRL-Squeezing,Candeloro2021-Squeezing} is a central issue for QM, whereas light-matter
interaction~\cite{Diaz2019RevModPhy,Kockum2019NRP,Eckle-Book-Models,JC-Larson2021,Boite2020,Qin-ExpLightMatter-2018,Qin2024PhysRep,LiPengBo-Magnon-PRL-2024} has been arising as
an ideal platform to provide different quantum resources~\cite{Garbe2020,Montenegro2021-Metrology,Chu2021-Metrology,Garbe2021-Metrology,Ilias2022-Metrology, Ying2022-Metrology,Gietka2023PRL-Squeezing,YangZheng2023SciChina,Hotter2024-Metrology,Alushi2024PRL,Mukhopadhyay2024PRL,Mihailescuy2024,
Ying-Topo-JC-nonHermitian-Fisher,*Ying-Topo-JC-nonHermitian-Fisher-Cover,Ying-g2hz-QFI-2024,*Ying-g2hz-QFI-2024-Cover,
Ying-g1g2hz-QFI-2025,Ying2025g2A4,*Ying2025g2A4-Cover,Ying-g2Stark-QFI-2025,Gietka2025PRL100802,Mihailescu2025CQMtutorial,QiaoFeng2026SpinSqueeze,QiuYi2025gA2,QiaoFeng2016AsymPolaron}.

Indeed, apart from its extensive pertinence to quantum information and quantum
computation~\cite{Diaz2019RevModPhy,Romero2012,Stassi2020QuComput,Stassi2018,Macri2018},
photon blockade~\cite{Boite2016-Photon-Blockade,Ridolfo2012-Photon-Blockade,LiaoJQ2020BlockadeJC,Ma2026PRL-Strong-2PB,Felicetti2026PRXQuantumBlockade,ZhouPRL2025UnivPhoBlkd, Carmichael1985,Birnbaum2005,CHEN2005PLA103,Shamailov2010,Liew2010,Hamsen2017,Garziano2017,Flayac2017,Han2026WeakTPB,Ying2026StarkTPB,Han2026TPBultrastrong,
Hamsen2017,Garziano2017,Flayac2017,FengLJ2021TPB,Kudlaszyk2019PRATPB,QianBin2018praTPB,Miranowicz2013praTPB}, condensed matter~\cite{LiuM2017PRL,Irish2017,Kockum2019NRP}, nanowires~\cite{Ying2026GeometricRabi,Ying2026GeometricRabi,Ying2026GeometricRabi,Ying-2021-AQT,*Ying-2021-AQT-Cover,Ying-gapped-top,Ying-Stark-top,*Ying-Stark-top-Cover,Ying-Spin-Winding,*Ying-Spin-Winding-Cover,Ying-JCwinding,Nagasawa2013Rings,Ying2016Ellipse,Ying2017curvedSC,Ying2020PRR,Gentile2022NatElec}
and cold atoms~\cite{LinRashbaBECExp2013Review,LinRashbaBECExp2011,LiuYing02025exoticSOC2Ring,*LiuYing02025exoticSOC2Ring-Cover,LiuYing02025KaleidoscopeDDI}, light-matter interaction~\cite{Rabi-Braak,Eckle-Book-Models,JC-Larson2021} has established paradigmatic examples for promising applications in
QM~\cite{Garbe2020,Montenegro2021-Metrology,Chu2021-Metrology,Garbe2021-Metrology,Ilias2022-Metrology, Ying2022-Metrology,Gietka2023PRL-Squeezing,YangZheng2023SciChina,Hotter2024-Metrology,Alushi2024PRL,Mukhopadhyay2024PRL,Mihailescuy2024,
Ying-Topo-JC-nonHermitian-Fisher,*Ying-Topo-JC-nonHermitian-Fisher-Cover,Ying-g2hz-QFI-2024,*Ying-g2hz-QFI-2024-Cover,
Ying-g1g2hz-QFI-2025,Ying2025g2A4,*Ying2025g2A4-Cover,Ying-g2Stark-QFI-2025,Gietka2025PRL100802,Mihailescu2025CQMtutorial,QiaoFeng2026SpinSqueeze,QiuYi2025gA2,QiaoFeng2016AsymPolaron}, with various quantum origins for measurement sensitivity, including displacement, squeezing, asymmetry, transitions and their combinations~\cite{Ying-g2hz-QFI-2024,*Ying-g2hz-QFI-2024-Cover,Ying-g1g2hz-QFI-2025}.
In particular, an intriguing phenomenon in light-matter systems is the finite-component quantum phase transitions~\cite{Liu2021AQT,Ashhab2013,Ying2015,Hwang2015PRL,Hwang2016PRL,Irish2017,
LiuM2017PRL,Ying-2018-arxiv,Ying2020-nonlinear-bias,Ying-2021-AQT,Ying-gapped-top,Ying-Stark-top,Ying-Spin-Winding,Ying-JCwinding,
Ying-Topo-JC-nonHermitian,Ying-Topo-JC-nonHermitian-Fisher,Ying-gC-by-QFI-2024,Ying-g2hz-QFI-2024,Ying-g1g2hz-QFI-2025,Ying2025g2A4,Ying2026GeometricRabi,
Grimaudo2022q2QPT,Grimaudo2023-Entropy,Grimaudo2024PRR,Zhu2024PRL,DeepStrong-JC-Huang-2024},
which provides a recently arising quantum resource from criticality for QM~\cite{Garbe2020,Montenegro2021-Metrology,Chu2021-Metrology,Garbe2021-Metrology,Ilias2022-Metrology, Ying2022-Metrology,YangZheng2023SciChina,Gietka2023PRL-Squeezing,Hotter2024-Metrology,Alushi2024PRL,Mukhopadhyay2024PRL,Mihailescuy2024,
Ying-Topo-JC-nonHermitian-Fisher,*Ying-Topo-JC-nonHermitian-Fisher-Cover,Ying-g2hz-QFI-2024,*Ying-g2hz-QFI-2024-Cover,
Ying-g1g2hz-QFI-2025,Ying2025g2A4,*Ying2025g2A4-Cover,Ying-g2Stark-QFI-2025,Gietka2025PRL100802,Mihailescu2025CQMtutorial,QiuYi2025gA2,LiJiong2026PRL},
aside from squeezing~\cite{Maccone2020Squeezing,Lawrie2019Squeezing,Gietka2023PRL-Squeezing,Gietka2023PRL2-Squeezing,Candeloro2021-Squeezing} and entanglement~\cite{Pezze2018entangelment}. Squeezing as an earliest QM resource has been exhaustively explored, while
entanglement suffers from the difficulties of producing
and maintaining due to its vulnerability~\cite{Horodecki2009entanglement}
and also its detection is often complex and challenging~\cite{Guhne2009EntanglementDetection}. In contrast, critical QM in light-matter interactions benefits not only from the advantages of high controllability and tunability in coupling strength~\cite{Diaz2019RevModPhy,Kockum2019NRP,Eckle-Book-Models,JC-Larson2021,Boite2020,Qin-ExpLightMatter-2018,Qin2024PhysRep,LiPengBo-Magnon-PRL-2024}, but also from the globalizibility of criticality~\cite{Ying2022-Metrology,Ying-g2hz-QFI-2024,*Ying-g2hz-QFI-2024-Cover,Ying-g1g2hz-QFI-2025,Ying2025g2A4,*Ying2025g2A4-Cover,Ying-g2Stark-QFI-2025,QiuYi2025gA2}.

Still, criticality as novel QM resource is also confronted with problem from diverging preparation time of the probe state (PTPS)~\cite{Garbe2020,Ying2022-Metrology,Gietka2022-ProbeTime,Ying-g2hz-QFI-2024,*Ying-g2hz-QFI-2024-Cover,Ying-g1g2hz-QFI-2025,Ying2025g2A4,*Ying2025g2A4-Cover}. One way to surmount this difficulty is the nonlinear critical QM which can reduce the PTPS dramatically~\cite{Ying2022-Metrology,Ying-g2hz-QFI-2024,*Ying-g2hz-QFI-2024-Cover,Ying-g1g2hz-QFI-2025,Ying2025g2A4,*Ying2025g2A4-Cover,Ying-g2Stark-QFI-2025,QiuYi2025gA2}. Another way out may be the dynamical critical QM~\cite{Chu2021-Metrology,QiuYi2025gA2} where the initial state may be not essential~\cite{QiuYi2025gA2}. A particularly fascinating aspect worthy of notice in dynamical critical QM is that time may become a novel resource for raising MP, in the sense that the quantum Fisher information (QFI)~\cite{Cramer-Rao-bound,Taddei2013FisherInfo,RamsPRX2018,Ying-gC-by-QFI-2024}, which characterizes the upper bound of
MP, persistently grows with time in an ideal situation~\cite{Chu2021-Metrology,QiuYi2025gA2}. However, this unconventional resource from time is always suppressed by the presence of dissipation in realistic situations~\cite{QiuYi2025gA2}. A way to maintain the increasing trend of the time resource is highly desirable.

In this work we propose to maintain the time resource by dissipation
suppression with balanced gain and loss. By solving Lindblad master equation for dynamics of a general quadratic model of bosonic mode, we demonstrate that the quadrature MP and QFI possess a quadratic increasing law in the ideal situation without dissipation, which is however ruined by an exponential decay in the presence of dissipation. With the gain-loss balance, the first-moment dynamics recovers the ideal case and the increasing trend is restored to a linear increasing law in long-time evolution, which maintains the persistent growing of time resource. By adjusting the moment angle we also realize the optimal scheme with MP saturating the upper bound limited by the QFI. Our proposal paves a way to save the time resource in combining with criticality resource for QM in realistic systems.

{\it System and dynamics.---}We consider a general single-mode bosonic system with the model Hamiltonian in a typical quadratic form~\cite{QiuYi2025gA2,Gietka2023PRL-Squeezing,Mihailescu2025CQMtutorial,SutherlandPRL2021quadraticModel}
\begin{equation}
	\hat{H}=\omega \hat{a}^{\dagger}\hat{a}+g\hat{a}^{2}+g^{*}(\hat{a}^{\dagger})^{2},
	\label{eq:Hamiltonian}
\end{equation}
where $\hat{a}$ and $\hat{a}^{\dagger}$ are the bosonic annihilation and creation operators, respectively, satisfying $[\hat{a},\hat{a}^{\dagger}]=1$. We can introduce the quadrature operators
$\hat{X}=\frac{\hat{a}+\hat{a}^{\dagger}}{\sqrt{2}}$ and
$\hat{P}=\frac{\hat{a}-\hat{a}^{\dagger}}{i\sqrt{2}} 
$
and the Hamiltonian can be written as
\begin{equation}
	\hat{H}=C_1 \hat{X}^2 + C_2 \hat{P}^2 + C_3 (\hat{X}\hat{P}+\hat{P}\hat{X}),
\end{equation}
where
$C_1=\frac{\omega}{2}+\mathrm{Re}(g)$,
$C_2=\frac{\omega}{2}-\mathrm{Re}(g)$ and
$C_3=-\mathrm{Im}(g)$.
For an observable $\hat{O}$, the single-MP based on error propagation is given by $(\Delta\epsilon)^2=\mathcal{F}_{O}^{-1}$
\begin{equation}
	\mathcal{F}_{O} =   \left|\partial_{\epsilon}\langle\hat{O}\rangle	\right|^2
       / \Delta\hat{O}^{2}
	,
	\quad
	\Delta\hat{O}^{2}
	=
	\langle\hat{O}^{2}\rangle
	-
	\langle\hat{O}\rangle^{2}.
	\label{eq:Precision-Fo}
\end{equation}

In the presence of coupling between the system and the environment, the dynamics is governed by the Lindblad master equation
\begin{equation}
	\frac{d\rho}{dt}=-i[\hat{H},\rho]+\gamma\mathcal{D}[\hat{a}]\rho+\kappa\mathcal{D}[\hat{a}^{\dagger}]\rho,
	\label{eq:master_general}
\end{equation}
where $\rho$ is the system density matrix and
$
	\mathcal{D}[\hat{L}]\rho=2\hat{L}\rho\hat{L}^{\dagger}
	-\{\hat{L}^{\dagger}\hat{L}, \rho \}
$
is the Liouvillian superoperator. Here, $\gamma$ and $\kappa$ denote respectively the rates of loss and gain in dissipation.

{\it $\gamma = \kappa =0$ case.---}In the ideal situation without dissipation, the dynamics is completely governed by the Heisenberg equation of motion so that the expectation of $\hat{O}$ evolves by $\frac{d}{dt}\langle\hat{O}\rangle =	-i\langle[\hat{O},\hat{H}]\rangle$.
As shown in Supplemental Material (SM), in the long-time behavior of the MP of $\hat{X}$ and $\hat{P}$ is dominated by a quadratic law
\begin{equation}
	\mathcal{F}_{X}, \mathcal{F}_{P} \sim t^2,
	\label{Eq-QFI-ideal}
\end{equation}
which is growing with time and becomes a potential resource for MP.

{\it $\gamma \neq 0 , \kappa =0$ case.---}In the presence of the dissipation, the growing trend will be suppressed. Following the dynamical equation $\frac{d}{dt}\langle\hat{O}\rangle = -i \langle [\hat{O}, H] \rangle -\gamma \left\langle \hat{O} a^\dagger a + a^\dagger a \hat{O} - 2 a^\dagger \hat{O} a   \right\rangle$, the MP is increasing in the short-time behavior, however in the long-time evolution it exponentially decreases
\begin{equation}
	\mathcal{F}_{X}, \mathcal{F}_{P} \sim t^2\exp(-2\gamma t),
	\label{Eq-QFI-dissipation}
\end{equation}
due to dissipation-induced exponential decay in the first moments $\langle \hat{X} \rangle$ and $\langle \hat{P} \rangle$ in the numerator of Eq.~\eqref{eq:Precision-Fo} (see in SM), which finally destroys the time resource.

{\it $\gamma = \kappa \neq0$ case.---}We can add a gain to balance the loss in dissipation, which is feasible~\cite{XuePeng2017NatPhyBalanceGainLoss,Li2025npjEqualGainLoss,Xiong2023TunableBosonicGain,Pieczarka2017LargerGain}. Under the balanced condition $\gamma=\kappa$, the dissipative term can be written as a  double-iterating commutator [see in SM]
\begin{equation}
	\frac{d}{dt}\langle\hat{O}\rangle
	=
	-i\langle[\hat{O},\hat{H}]\rangle
	-
	2\gamma
	\left\langle
	[[\hat{O},\hat{a}^{\dagger}],\hat{a}]
	\right\rangle .
	\label{eq:operator_dynamics}
\end{equation}
For linear combinations of creation or annihilation operators, the double-iterating commutator in the dissipative term vanishes: $[[\hat{O},\hat{a}^{\dagger}],\hat{a}]=0$, which retrieves the pure Heisenberg equation in the absence of dissipation. In other words, with gain-loss balance, the dynamics of a linear operator is completely the same as the ideal situation without dissipation. Therefore, it does not cause the exponential decay in the first-moment dynamics.

Still, the dissipative effect may partially enter the second-moment dynamics. In fact, for the mean values and the covariance matrix of $\hat{X}$ and $\hat{P}$,
\begin{equation}
	\boldsymbol{\mu}
	=
	\begin{pmatrix}
		\langle \hat{X} \rangle \\
		\langle \hat{P} \rangle
	\end{pmatrix},
	\boldsymbol{\Sigma}
	=
	\begin{pmatrix}
		\langle\hat{X}^{2}\rangle-\langle\hat{X}\rangle^{2}
		&
		\frac{1}{2}\langle\hat{G}\rangle
		-
		\langle\hat{X}\rangle\langle\hat{P}\rangle
		\\
		\frac{1}{2}\langle\hat{G}\rangle
		-
		\langle\hat{X}\rangle\langle\hat{P}\rangle
		&
		\langle\hat{P}^{2}\rangle-\langle\hat{P}\rangle^{2}
	\end{pmatrix}
\end{equation}
where $\hat{G}=\hat{X}\hat{P}+\hat{P}\hat{X}$, the dynamical equations
	\begin{eqnarray}
	\frac{d}{dt}
	\begin{pmatrix}
		\langle \hat{X} \rangle \\
		\langle \hat{P} \rangle
	\end{pmatrix}
	&=& 2
	\begin{pmatrix}
		C_3 & C_2 \\
		-C_1 & -C_3
	\end{pmatrix}
	\begin{pmatrix}
		\langle \hat{X} \rangle \\
		\langle \hat{P} \rangle
	\end{pmatrix}
\\
	\frac{d}{dt}
	\begin{pmatrix}
		\langle \hat{X}^2 \rangle \\
		\langle \hat{P}^2 \rangle \\
		\langle \hat{G} \rangle
	\end{pmatrix}
	&=& 2
	\begin{pmatrix}
		2 C_3 & 0 & C_2 \\
		0 & -2 C_3 & -C_1 \\
		-2 C_1 & 2 C_2 & 0
	\end{pmatrix}
	\begin{pmatrix}
		\langle \hat{X}^2 \rangle \\
		\langle \hat{P}^2 \rangle \\
		\langle \hat{G} \rangle
	\end{pmatrix}
	+
	\begin{pmatrix}
		2 \gamma \\
		2 \gamma \\
		0
	\end{pmatrix}.\nonumber
	\end{eqnarray}
can be solved exactly, with the analytical solution
\begin{eqnarray}
\langle \hat{X}\rangle  &=&C_{X1}\sin ({2\omega _{0}t)}+C_{X2}\cos ({2\omega _{0}t)},  \notag \\
\langle \hat{P}\rangle  &=&C_{P1}\sin ({2\omega _{0}t)}+C_{P2}\cos ({2\omega _{0}t),}  \notag \\
\langle \hat{X}^{2}\rangle  &=&A_{1}\sin (4\omega _{0}t)+A_{2}\cos (4\omega _{0}t)+A_{3}t+A_{0}, \\
\langle \hat{P}^{2}\rangle  &=&B_{1}\sin (4\omega _{0}t)+B_{2}\cos (4\omega _{0}t)+B_{3}t+B_{0}, \notag \\
\langle \hat{G}\rangle  &=&C_{G1}\sin (4\omega _{0}t)+C_{G2}\cos (4\omega _{0}t)+C_{G3}t+C_{G0},  \notag
\end{eqnarray}%
where the coeffecients are time-independent and we leave in the SM.
We see that the mean values $\boldsymbol{\mu}(t)$ undergo periodic motion along an elliptical trajectory in phase space at frequency $2\omega_0$ with $\omega_0=\sqrt{C_1C_2-C_3^2}$. In the long-time evolution, the covariance matrix grows linearly $\boldsymbol{\Sigma}(t)\sim t$ due to the dominating $A_{3}$,$B_{3}$,$C_{G3}$ terms.

This dynamical behavior is of significant importance for parameter estimation. In the long-time limit,
\begin{equation}
	\boldsymbol{\mu}'(t)
	\sim
	(\omega_0'/\omega_0)t,
	\label{eq:first_moment_sensitivity}
\end{equation}
where the prime $'$ denotes the derivative with respect to the parameter $\epsilon$ to be estimated. This means that, although $\boldsymbol{\mu}(t)$ itself remains bounded, its parameter response can accumulate linearly with the evolution time. Moreover, as the system approaches the critical regime by $\omega_0 \rightarrow 0$, the decrease in $\omega_0$ can further critically enhance the MP.

As a consequence,
$ 
	\partial_{\epsilon}\langle\hat{X}\rangle,
	\partial_{\epsilon}\langle\hat{P}\rangle
	\sim t
$, $	
	\Delta\hat{X}^{2},
	\Delta\hat{P}^{2}
	\sim t,
$ 
which lead us to
\begin{equation}
	\mathcal{F}_{X},
	\mathcal{F}_{P}
	\sim t.
	\label{eq:quadrature_sensitivity_scaling}
\end{equation}
This shows that, with the balanced gain and loss, although the system is continuously subject to environmental fluctuations, the parameter precision based on quadrature measurements does not decay during long-time evolution. Instead, the growing trend of the time resource is restored in a linear way.

{\it $\gamma \neq \kappa $ case.---}We can also extract the long-time scaling for unequal gain and loss $\delta=\gamma-\kappa$
\begin{equation}
	\mathcal{F}_{X},
	\mathcal{F}_{P}
	\sim t^2 \delta / [\exp(2\delta t)-1]
	\label{eq:Fxp-small-imbabalance}
\end{equation}
which manifests a linear growing $\mathcal{F}_{X}, \mathcal{F}_{P}\rightarrow t$ within a time window $0\ll t\ll 1/|\delta|$ at a small $|\delta|$ and finally restores the quadratic growing $\mathcal{F}_{X}, \mathcal{F}_{P}\rightarrow t^2$ in larger gain $\kappa>\gamma$ with expanding moments (see SM).

{\it Maintained time resource in QFI.---}We further investigate the QFI~\cite{Cramer-Rao-bound,Taddei2013FisherInfo,RamsPRX2018,Ying-gC-by-QFI-2024} which gives the upper bound of MP. To have an analytical analysis, we consider a Gaussian state as the initial state. Since $\hat{H}$ is quadratic and the Lindblad operators are linear, Gaussian states remain Gaussian under the evolution~\cite{Weedbrook2012Gaussian,Barthel2022Gaussian}. The QFI of a single-mode Gaussian state consists of three parts~\cite{PinelPRA2013GausssianQFI}
\begin{equation}
	I_\epsilon=
	\underbrace{\frac{\mathrm{Tr}[(\boldsymbol{\Sigma}^{-1}\boldsymbol{\Sigma}')^2]}{2(1+p^2)}}_{I_\Sigma}
	+\underbrace{\frac{2(p')^2}{1-p^4}}_{I_p}
	+\underbrace{\boldsymbol{\mu}'^{\mathrm T}\boldsymbol{\Sigma}^{-1}\boldsymbol{\mu}'}_{I_\mu},
	\label{eq:QFI}
\end{equation}
respectively from the first-moment response ($I_\mu$), second-moment response ($I_\Sigma$) and state-purity response ($I_p$) where $p=|\det\boldsymbol{\Sigma}|^{-\frac{1}{2}}/2$ is the purity of state. From the preceding moment dynamics, the long-time scaling relations are known to be  $\boldsymbol{\mu}'(t)\sim t, ~\boldsymbol{\Sigma}'(t)\sim t, \boldsymbol{\Sigma}^{-1}(t)\sim t^{-1}, ~p\sim t^{-1}, ~p'\sim t^{-1}$. Therefore, the three components of $I_\epsilon$ also correspond to different time scaling relations:
\begin{equation}
	I_\Sigma\sim \mathrm{constant},
	\qquad
	I_p\sim t^{-2},
	\qquad
	I_\mu\sim t.
\end{equation}
In the long-time evolution, the dynamics of $I_\epsilon$ is mainly determined by $I_\mu$, which maintains the growing linearly
\begin{equation}
	I_\epsilon \simeq \boldsymbol{\mu}'^{\mathrm T} \boldsymbol{\Sigma}^{-1} \boldsymbol{\mu}' \sim t,
\end{equation}
in contrast to suppressed QFI $I_\epsilon \sim t^2\exp(-2\gamma t)+constant$ in dissipation. Similar linear growing $I_\mu\sim t$ is available
at a small $|\delta|$ for $0\ll t\ll 1/|\delta|$,
as obtained from the $\gamma\neq\kappa$ QFI
\begin{equation}
	I_\epsilon
	\sim t^2 \delta / [\exp(2\delta t)-1]
	\label{eq:QFI-small-imbabalance}
\end{equation}
which finally retrieves the quadratic growing law $I_\epsilon\sim t^2$ in larger gain (see in SM).

\begin{figure}[t]
	\centering
	\includegraphics[width=7cm]{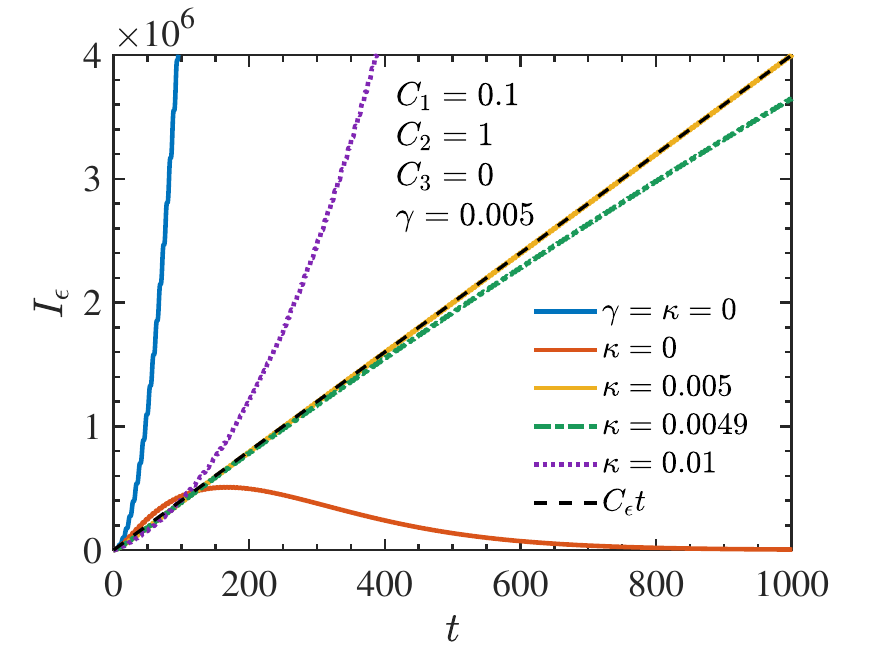}
	\caption{{\it Restored time resource by balance of gain ($\kappa$) and loss ($\gamma$).}
		Time evolutions of numerical QFI ($I_\epsilon$), in quadratic growing in the absence of dissipation [blue (gray)], exponentially suppressed by dissipation [red (dark gray)], restored in a linear increasing by gain-loss balance [dark yellow (light gray), reproduced by analytical result $C_\epsilon t$ in \eqref{eq:QFI-Ct} (black dashed)] and also at small gain-loss imbalance [green dot-dashed], and retrieved quadratic
growing in larger gain (dotted). Here, the initial state is a coherent state $|\alpha=1+i\rangle$ and the parameter $\epsilon$ to be estimated is $C_1$, the same for further figures.
	}
	\label{Fig-QFI-time}
\end{figure}

The numerical results in Fig.~\ref{Fig-QFI-time} demonstrate this time-scaling behavior. In the ideal situation without dissipation [blue (gray) line], $I_\epsilon$ grows quadratically. Under conventional dissipation [red (dark gray) line], the first moment of the system undergoes exponential decay, so the parameter information accumulated at early times is ultimately suppressed by the dissipative process. In contrast, with the balanced gain and loss [dark yellow (light gray) line], the first moment remains bounded and oscillatory, its parameter information can still accumulate over time, and the covariance matrix grows only linearly. Therefore, the system can continue to accumulate parameter information during long-time evolution, thereby exhibiting QFI time behavior markedly different from that of conventional dissipative systems.

\begin{figure}[t]
	\centering
	\includegraphics[width=7cm]{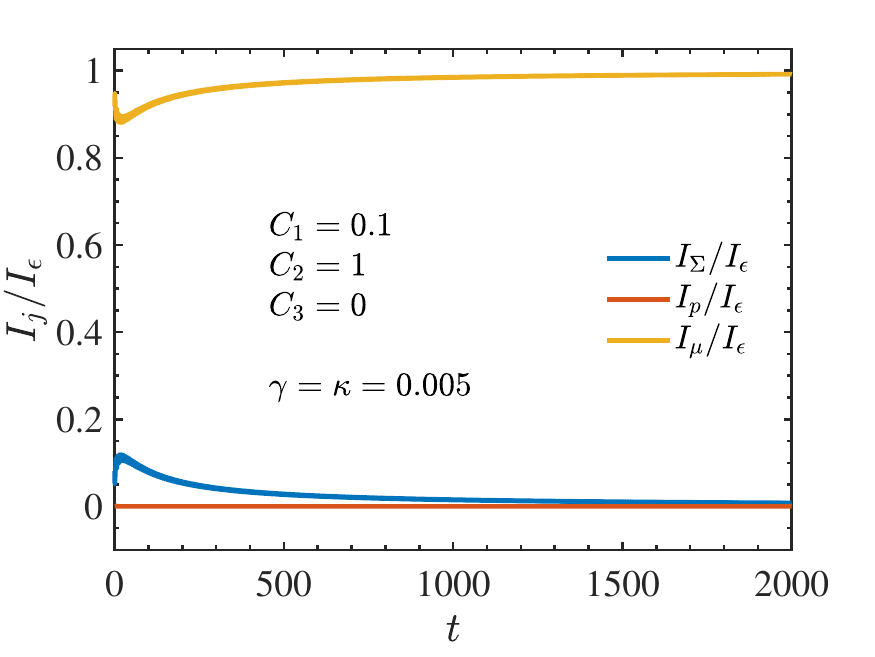}
	\caption{{\it Contribution portions in the QFI ($I_\epsilon$) evolution with gain-loss balance.} The first-moment component [$I_\mu$, dark yellow (light gray)] is dominating, while the second-moment component [$I_\Sigma$, blue (gray)] is small and the state-purity response [$I_p$, red (dark gray)] almost vanishes throughout.
	}
	\label{fig:QFI_part}
\end{figure}

Fig.~\ref{fig:QFI_part} further compares the contributions of the three QFI components. Although there is a considerable contribution at short times, $I_\Sigma$ [blue (gray) line]  decays to a negligible contribution rate as the time increases, while $I_p$ [horizontal red (dark gray) line] always remains vanishingly small. In contrast, despite of a short-time small dip, the contribution of $I_\mu$ [dark yellow (light gray) line] remains dominating in the QFI.

{\it Criticality-enhanced MP.---}Consider a general single-mode Gaussian initial state~\cite{Weedbrook2012Gaussian,PinelPRA2013GausssianQFI} $\rho_0=D(\alpha)S(r)\rho^{\mathrm{th}}(\beta)S^{\dagger}(r)D^{\dagger}(\alpha)$, where $D(\alpha)$ and $S(r)$ are displacement and squeezing operators, respectively, and $\rho^{\mathrm{th}}(\beta)$ is the thermal state. The analytical expression for the long-time QFI growth rate at $\gamma=\kappa$ is
\begin{equation}
	\begin{aligned}
		&\mathcal{I}_{\epsilon} \simeq
		\mathcal{C}_{\epsilon}t
		\qquad
		t\rightarrow\infty,\\
		&\mathcal{C}_{\epsilon}=
		\frac{2(C_1'C_2+C_1C_2'-2C_3C_3')^2}{\omega_0^2(C_1+C_2)\gamma}\tilde{c}(\alpha),\\
		&\tilde{c}(\alpha)=C_1\mathrm{Re}^2(\alpha)+C_2\mathrm{Im}^2(\alpha)+2C_3\mathrm{Re}(\alpha)\mathrm{Im}(\alpha).
		\label{eq:QFI-Ct}
	\end{aligned}
\end{equation}
We leave the $\mathcal{I}_{\epsilon}$ expressions of other cases in SM.

\begin{figure}[t]
	\centering
	\includegraphics[width=7cm]{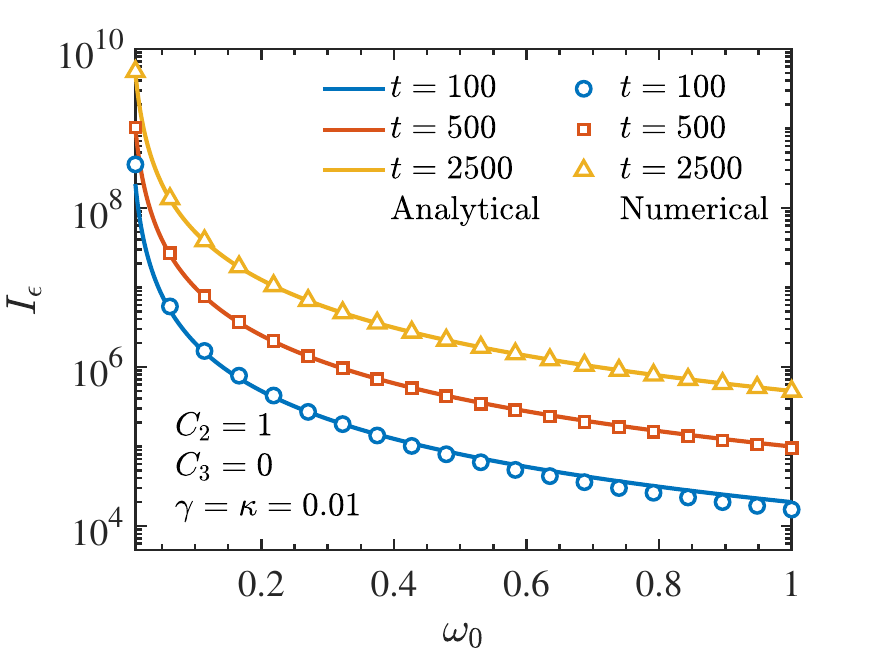}
	\caption{{\it Synergy of criticality enhancement and time resource restored by gain-loss balance.}
		QFI ($I_\epsilon$) is large and increases with time, as illustrated by $t=100$ (circles), $t=500$ (squares) and $t=2500$ (triangles), divergently enhanced as $\omega_0$ approaches to critical point $\omega_0 \rightarrow 0$. The solid lines denote the analytical results in agreements with the numerical ones (symbols).
	}
	\label{fig:critical_QFI}
\end{figure}

As the system approaches the dynamical critical point, $\omega_0\rightarrow0^+$, the long-time QFI diverges in a manner of $\mathcal{C}_{\epsilon}\sim\omega_0^{-2}$. Therefore, in the long-time evolution, as $\omega_0$ decreases, the response of the system to parameter variations is significantly enhanced. Fig.~\ref{fig:critical_QFI} illustrates this dynamical criticality behavior. Gain-loss balance eliminates the exponential decay present in conventional dissipative case and criticality enhances the response of the parameter to the dynamics by lowering the characteristic frequency. Their synergy gives rise to a critical long-time metrological advantage.

Still, it should be reminded that Eq.~\eqref{eq:QFI-Ct} requires a nonzero numerator, i.e., $\tilde{c}(\alpha)\neq 0$ and $(\omega_0^2)'\neq 0$, with $\omega_0^2=C_1C_2-C_3^2=(\omega^2-4|g|^2)/4$. Here, the nonvanishing $(\omega_0^2)'$ condition indicates that the direction in which the chosen parameter $\epsilon$ varies must enable softening of $\omega_0$. For example, if the parameter only changes the phase of $g$, the above dynamical behavior will disappear.

\begin{figure}[t]
	\centering
	\includegraphics[width=7cm]{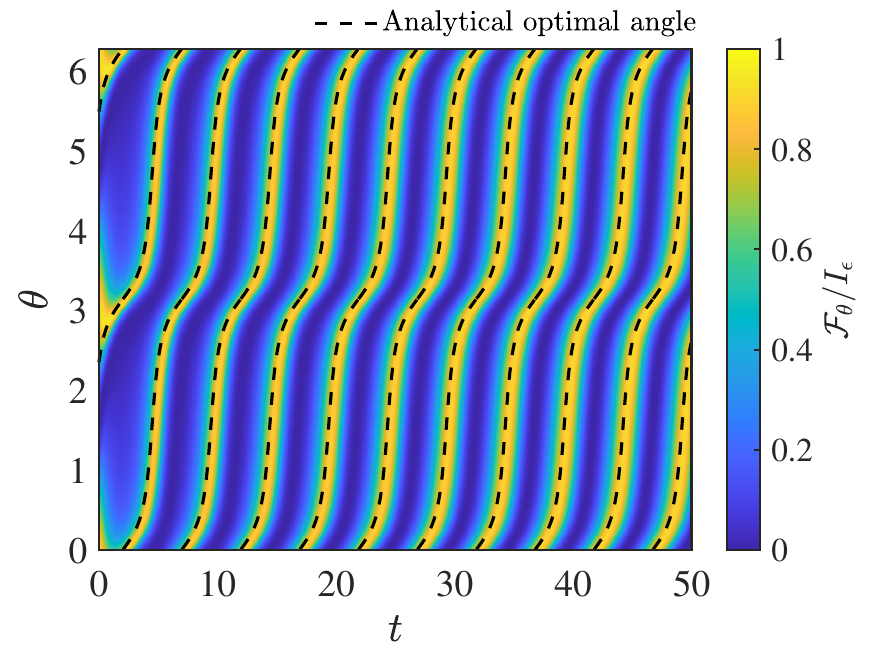}
	\caption{{\it Realizability of the optimal measurement scheme.}
		Saturation of the MP relative to the QFI may be asymptotically reached by tuning the moment angle $\theta$ to the yellow (light gray) stripes, as confirmed by the analytical optimal angle $\theta_{opt}$ (dashed lines). Here $C_1=0.1,~C_2=1,~C_3=0,~\gamma=\kappa=0.01$.
	}
	\label{fig:theta-optimization}
\end{figure}

{\it Realizability of the optimal measurement scheme.---}The QFI provides the theoretical precision limit achievable by all possible measurement schemes, but in practical measurement we still need to find the scheme that can efficiently extract this information. Consider the linear measurement operator constructed from  $\boldsymbol{\mu}$:
\begin{equation}
	\hat{O}_{\theta}=\boldsymbol{u}^{\mathrm T}\boldsymbol{\mu}
	=\sin \theta \hat{X}+\cos \theta\hat{P},
	\quad
	\boldsymbol{u}=
	\begin{pmatrix}
		\sin \theta \\
		\cos \theta
	\end{pmatrix}
	\label{eq:quadrature_measurement}
\end{equation}
where $\theta$ is the rotation angle of the measurement operator. By the Cauchy--Schwarz inequality, the MP satisfies (see SM for derivation)
\begin{equation}
	\mathcal{F}_{\theta}
	=\frac{\left|\partial_{\epsilon}\langle\hat{O}_{\theta}\rangle\right|^2}{\Delta\hat{O}_{\theta}^{\,2}}
	=\frac{(\boldsymbol{u}^{\mathrm T}\boldsymbol{\mu}')^2}{\boldsymbol{u}^{\mathrm T}\boldsymbol{\Sigma}\boldsymbol{u}}
	\leq \boldsymbol{\mu}'^{\mathrm T}\boldsymbol{\Sigma}^{-1}\boldsymbol{\mu}'
	=I_\mu.
	\label{eq:quadrature_FI}
\end{equation}
Here the equality holds when $\tan \theta_{opt}=-\langle P(t) \rangle/\langle X(t) \rangle$. Therefore, in the long-time limit, by appropriately choosing the measurement angle $\theta$ as shown by the numerical yellow (light gray) stripes and confirmed by analytical $\theta_{opt}$ (dashed lines) in Fig.~\ref{fig:theta-optimization}, a simple linear-operator measurement scheme can asymptotically saturate the QFI and reach the theoretical precision limit.

{\it Conclusions.---}We have proposed to restore the time resource, which is suppressed by dissipation, in criticality-enhanced QM by balance of gain and loss. Indeed, we found that balanced dissipation can produce a dynamical behavior distinct from that of conventional dissipative systems: The first quadrature moment recovers the dynamics in the ideal situation without dissipation, and the second moment grows linearly. This dynamical behavior is of significant importance in QM. In the long-time evolution, the MP and QFI no longer decay but instead maintain linear growth. Meanwhile, the sensitivity of the parameter response is critically enhanced at the soft mode. By choosing the optimal angle of the linear operator measurement, MP saturating the QFI can be achieved. Finally the quadratic growing in ideal case can also be retrieved in larger gain with expanding moments. Our proposal paves a way to save the time resource in combining with criticality resource for QM in realistic systems

\bigskip
{\bf Acknowledgments---}This work was supported by the National Natural Science Foundation of China (Grants No. 12474358 and No. 12247101).

\bibliography{Refs-2026-12-15-gain-loss-2}

\end{document}